\documentclass[%
 reprint,
superscriptaddress,
 amsmath,amssymb,
 aps,
floatfix,
]{revtex4-2}

\usepackage{graphicx}
\usepackage{dcolumn}
\usepackage{bm}

\usepackage{multirow,array}
\usepackage{chemformula}
\usepackage[version=4]{mhchem}

\begin{document}

\title{Bead-based Matsubara instanton theory for efficient tunneling-rate calculations}

\author{Ziyan Ye}
\affiliation{Department of Chemistry, Shanghai Key Laboratory of Molecular Catalysis and 
Innovative Materials, State Key Laboratory of Porous Materials for Separation and Conversion, 
Fudan University, Shanghai 200438, P. R. China}

\author{Ming-Zheng Du}
\affiliation{Department of Chemistry, Shanghai Key Laboratory of Molecular Catalysis and 
Innovative Materials, State Key Laboratory of Porous Materials for Separation and Conversion, 
Fudan University, Shanghai 200438, P. R. China}

\author{Eric R. Heller}
\affiliation{Institute of Physics, University of Freiburg, Hermann-Herder-Strasse 3, 79104
Freiburg, Germany}

\author{Dong H. Zhang}
\affiliation{State Key Laboratory of Chemical Reaction Dynamics, Dalian Institute of Chemical 
Physics, Chinese Academy of Sciences, Dalian 116023, P. R. China}
\affiliation{University of Chinese Academy of Sciences, Beijing 100049, China}

\author{Jeremy O. Richardson}
\affiliation{Department of Chemistry and Applied Biosciences, ETH Z\"urich, Z\"urich 8093,
Switzerland}

\author{Wei Fang}
\email{wei\_fang@fudan.edu.cn}
\affiliation{Department of Chemistry, Shanghai Key Laboratory of Molecular Catalysis and 
Innovative Materials, State Key Laboratory of Porous Materials for Separation and Conversion, 
Fudan University, Shanghai 200438, P. R. China}

\begin{abstract}
Ring-polymer instanton theory provides a practical framework for calculating nuclear tunneling rates.
However, convergence can require many discretization points, or beads, along the tunneling path, making the cumulative cost of gradient and Hessian evaluations a major computational bottleneck.
We introduce a bead-based Matsubara instanton theory that replaces conventional Trotter factorization with a spectral description of imaginary-time tunneling paths and an analytical treatment of high-frequency fluctuations.
To further reduce the bead requirement at low temperatures, we combine it with an adaptive imaginary-time grid method.
Across a two-dimensional model and two molecular reactions spanning shallow to deep tunneling, the resulting adaptive Matsubara instanton formulation reproduces the infinite-bead semiclassical rates to within 1\% using only 6--48 beads, a reduction by factors of 2--21 relative to conventional Trotter discretization, with gains increasing in the deep tunneling regime.
This performance reflects two complementary features: rapid convergence of the tunneling action and accurate recovery of high-frequency Matsubara contributions to the rate prefactor through a local harmonic approximation, without requiring additional beads.
Evaluating the Matsubara instanton rate on an existing Trotter path also improves convergence in most cases without reoptimization or additional energy or derivative evaluations.
The theory enables efficient instanton calculations within the standard optimization workflow, offering a route to larger molecular systems using high-accuracy electronic structure methods.

\begin{description}
\item[Keywords]
Nuclear tunneling; ring-polymer instanton theory; Matsubara frequency;\\
path integral; reaction rate.
\end{description}
\end{abstract}

\maketitle

\section{Introduction}
\label{sec:introduction}

Nuclear tunneling can reshape the kinetics and selectivity of chemical reactions, enabling nuclei to traverse classically forbidden regions and making reactivity sensitive to the interplay of nuclear mass and barrier geometry.\cite{MeisnerKaestner2016Review,Schreiner2020Review} 
Experimental observations in enzymatic proton transfer and room-temperature catalytic hydrogenation demonstrate its relevance across biological and synthetic chemistry.\cite{Masgrau2006ProtonTunneling,Wu2025ConcertedTunneling}  
At low temperatures, it can sustain reactions that would otherwise be kinetically inaccessible,\cite{Kaestner2014Review} while its sensitivity to barrier width can govern product selectivity.\cite{Schreiner2011TunnelingControl} 
Developing a predictive, molecular-level understanding of these phenomena calls for quantum rate theories that identify the collective nuclear motion underlying tunneling and quantify its influence on chemical reactivity.

Ring-polymer instanton (RPI) theory provides a practical realization of semiclassical instanton theory within the imaginary-time path-integral formulation of quantum statistical mechanics.\cite{Andersson2009QuantumTST,RichardsonAlthorpe2009,Kaestner2014Review,Richardson2018Review}  
In this formulation, a dominant periodic stationary path in imaginary time, known as the instanton, is represented by a cyclic chain of replicas, or beads.  
The instanton's Euclidean action determines the leading exponential contribution to the rate, while fluctuations around the path determine the prefactor.\cite{Richardson2016Derivation}  
Beyond predicting reaction rates in enzymes and low-temperature chemistry,\cite{Rommel2012GlutamateMutase,Fang2021DensityOfStates,Jelenfi2025Alanine} instanton methods have elucidated collective tunneling in hydrogen-bonded clusters,\cite{Richardson2016WaterHexamer} atomic and molecular diffusion on surfaces,\cite{Fang2017HydrogenDiffusion,Fang2020NC} and double hydrogen transfer in surface-supported molecular switches.\cite{LitmanRossi2020}
Recent applications have also characterized heavy-atom tunneling and competing hydrogen- and carbon-dominated tunneling pathways. \cite{zhouHeavyAtom2023JACS,zhouHeavyAtom2024JACS,tangCompeting2025NC}

The major computational bottleneck in RPI calculations is evaluating the potential-energy surface (PES), its gradients, and its Hessians at the beads, with the number of evaluations proportional to the number of beads.  
The resulting computational cost is substantially higher than in conventional harmonic transition-state theory (TST), particularly when high-accuracy electronic structure methods are employed.   
The Trotter discretization introduces finite-bead errors in both the stationary action and the fluctuation prefactor, often requiring many beads to converge the rate, especially at low temperatures. 
To alleviate this problem, the adaptive imaginary-time grid method was developed specifically to address bead accumulation near the turning points at low temperatures by redistributing the beads along the tunneling path.\cite{RommelKaestner2011Grids}  
This enables a better representation of the tunneling path than the uniform imaginary-time grid with the same number of beads.
However, the method remains based on the Trotter discretization and therefore inherits its inherent convergence limitations.

Recently, Zeng and Manolopoulos introduced economized path integrals (Eco-PI), a distinct approach to reducing bead requirements by redesigning the ring-polymer kinetic spectrum.\cite{ZengManolopoulos2026EcoPI}
The internal mode frequencies are optimized against the exact harmonic radius of gyration over a range of physical frequencies, improving convergence in equilibrium calculations while retaining a bead-coordinate representation.
Eco-PI thus demonstrates that modifying the kinetic description can improve discretization efficiency within an established path-integral workflow.
Its frequency calibration, however, is based on stable harmonic reference systems and is not designed for the saddle-point configurations and fluctuation prefactors required in instanton rate calculations.

In this work, inspired by Eco-PI, we redesign the ring-polymer kinetic spectrum to reproduce the continuum Matsubara frequencies of imaginary-time nuclear motion.\cite{Kryvohuz2011}
We refer to the resulting formulation as bead-based Matsubara instanton theory.
The tunneling path is optimized in bead coordinates using the redesigned kinetic action.
An analytical treatment based on a local harmonic approximation then recovers the contribution of omitted high-frequency fluctuations to the rate prefactor using the bead Hessians already required for the rate calculation.
To further reduce the bead requirement at low temperatures, we combine Matsubara instanton theory with an adaptive imaginary-time grid derived from a reference Eckart potential.
Across the model and molecular benchmarks, the resulting adaptive-grid Matsubara (AM) instanton formulation reproduces the infinite-bead semiclassical rates to within 1\% using only 6--48 beads, a 2- to 21-fold reduction relative to the Trotter method.
The benefits of adaptive sampling increase with decreasing temperature, reducing the bead requirement by at least half relative to the uniform Matsubara grid at one-fifth of the crossover temperature.
Evaluating the Matsubara instanton rate on an existing Trotter path also improves convergence in most cases without reoptimization or additional energy or derivative evaluations.
These gains enable efficient instanton calculations within the standard optimization workflow, offering a route to larger molecular systems using high-accuracy electronic structure methods.

\section{Theory}
\label{sec:theory}

\subsection{Ring-polymer instanton theory}
\label{subsec:instanton-theory}

Ring-polymer instanton theory predicts reaction rates by locating the optimal
tunneling path.\cite{RichardsonAlthorpe2009,Richardson2018Review}
At temperature $T$, this path, called the instanton, is periodic in
imaginary time with period $\beta\hbar$, where
$\beta\equiv 1/(k_{\mathrm B}T)$, $k_{\mathrm B}$ is the Boltzmann
constant, and $\hbar$ is the reduced Planck constant.
The theory evaluates the tunneling contribution by a steepest-descent
approximation about this stationary path and Gaussian integration
over fluctuations around it.

Trotter discretization represents the path as a ring polymer
with $N$ beads $\boldsymbol{x}=(\boldsymbol{x}_1,\ldots,\boldsymbol{x}_N)$ 
equally separated in imaginary time by $\beta_N\hbar$,
where $\beta_N=\beta/N$,\cite{Trotter1959,RichardsonAlthorpe2009}
giving the ring-polymer potential
\begin{equation}
  \begin{aligned}
    U_{\mathrm T}(\boldsymbol{x})
    &=\sum_{j=1}^{N}\left[
      \frac{m|\boldsymbol{x}_{j+1}-\boldsymbol{x}_j|^2}
           {2\beta_N^2\hbar^2}
      +V(\boldsymbol{x}_j)\right],
  \end{aligned}
  \label{eq:trotter-action}
\end{equation}
where the subscript ``T'' denotes the Trotter discretization, $V$ is the original PES, 
and bead indices are periodic with $\boldsymbol{x}_{N+1}\equiv\boldsymbol{x}_1$. 
For notational simplicity, all degrees of freedom are mass-weighted such that they have the same mass $m$.
The harmonic links represent the kinetic
operator, while the bead potentials sample the original PES.
The instanton is the noncollapsed first-order saddle
$\widetilde{\boldsymbol{x}}$ of $U_{\mathrm T}$. In the continuous-time
limit, it is a periodic classical trajectory on the inverted PES.

The ring-polymer instanton rate takes the form
\begin{equation}
  k=A\exp(-S/\hbar),
  \label{eq:action-prefactor}
\end{equation}
where $A$ is the fluctuation prefactor and $S=\beta_N\hbar U$
is the Euclidean action evaluated at the instanton.
For the Trotter discretization, $U=U_{\mathrm T}(\widetilde{\boldsymbol{x}})$,
which we abbreviate as $U_{\mathrm T}$.
Gaussian fluctuations are governed by the mass-weighted Hessian
$\nabla^2U_{\mathrm T}/m$ at the instanton.
We separate the rigid-body motions and the permutation mode from the
remaining fluctuations. Overall translation and rotation give the
instanton partition functions $Z^{\mathrm{trans}}$ and $Z^{\mathrm{rot}}$,
respectively. The vibrational factor $Z_{\mathrm T}^{\mathrm{vib}}$
combines the permutation-mode contribution with the Gaussian integral
over the remaining modes. With $Z_{\mathrm R,\mathrm T}$ denoting the
total reactant partition function, the Trotter RPI rate $k_{\mathrm T}$
is given by\cite{Richardson2018Review}
\begin{align}
    k_{\mathrm{T}}
    &=\frac{1}{2\pi\beta\hbar}\frac{Z^{\mathrm{trans}}Z^{\mathrm{rot}}
             Z_{\mathrm T}^{\mathrm{vib}}}
            {Z_{\mathrm R}^{\mathrm{trans}}
Z_{\mathrm R}^{\mathrm{rot}}Z_{\mathrm R,\mathrm T}^{\mathrm{vib}}}
      e^{-\beta_N U_{\mathrm T}}, \label{eq:trotter-rate}\\
    Z_{\mathrm T}^{\mathrm{vib}}
    &=N^{f_0+1}
      \sqrt{\frac{2\pi mB_{N,\mathrm T}}{\beta_N\hbar^2}}\,
      \prod_{k=f_0+2}^{Nf}
      \frac{1}{\beta_N\hbar|\eta_{k,\mathrm T}|}, \label{eq:rpi-vibrational-factor}
\end{align}
where $B_{N,\mathrm T}=\sum_{j=1}^{N}
|\widetilde{\boldsymbol{x}}_{j+1}-\widetilde{\boldsymbol{x}}_j|^2$
is the permutation-mode geometric factor, 
$f$ is the number of physical degrees of freedom,
$f_0$ is the number of common translational and rotational zero
modes of the full path,
and $k$ labels fluctuation modes, with $\eta_{k,\mathrm T}^2$
the Hessian eigenvalues after
projecting out the rigid-body and permutation directions.
Translational and rotational partition functions have their usual classical forms. 
The reactant vibrational partition function (Eq.~\eqref{eq:trotter-reactant-vibrations}) uses the same Trotter discretization as the instanton. 


\subsection{Matsubara representation}
\label{subsec:kinetic-spectrum}

Inspired by Eco-PI,\cite{ZengManolopoulos2026EcoPI} we modify the
kinetic term of Eq.~\eqref{eq:trotter-action} while retaining its
bead coordinates and potential quadrature.
The Trotter springs form a quadratic operator that can be
diagonalized in an orthogonal real discrete Fourier basis
$\mathbf{C}$. This exposes the kinetic frequencies and provides
a direct way to change the discretization.
However, Eco-PI's fitting criterion targets equilibrium fluctuations at real
harmonic frequencies and does not cover imaginary frequencies near
reaction barriers.
We found that using Eco-PI frequencies directly in instanton calculations
offered no consistent improvement over the Trotter method.
To improve the stability of convergence, we therefore fix the frequency of each
retained Fourier mode at the Matsubara frequency as in Fourier instanton
formulations.\cite{Kryvohuz2011}
The same low-frequency modes describe the smooth part of the
imaginary-time path in Matsubara dynamics\cite{Hele2015Matsubara,Althorpe2021PathIntegral}
and its mean-field approximations.\cite{Hele2015Relation,Trenins2018MeanField}

\begin{figure}[htbp]
  \centering
  \includegraphics[width=\linewidth]{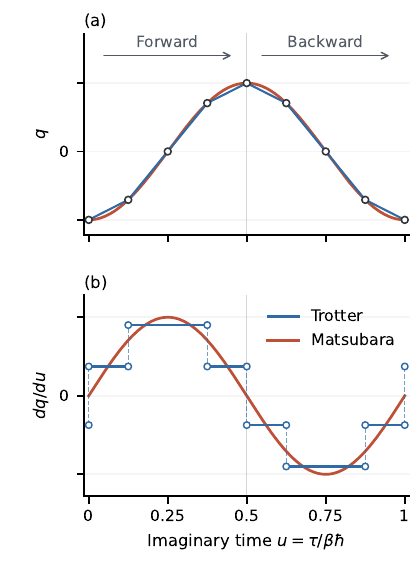}
  \caption{Path representations and imaginary-time derivatives for the
  same bead coordinates. (a) Trotter piecewise-linear interpolation
  (blue) and Matsubara trigonometric interpolation (red). Circles mark
  the shared beads. $u=\tau/\beta\hbar$ is dimensionless imaginary
  time.
  (b) The corresponding derivatives are piecewise constant for the Trotter representation
  and smooth for the Matsubara representation. Open blue circles indicate the one-sided
  values at the jumps. Both methods evaluate the potential at the shared beads.}
  \label{fig:representation}
\end{figure}

For the Matsubara representation, the highest retained Fourier mode is
$n=N/2$, with $N$ real variables per physical coordinate.
The subscript $\mathrm M$ denotes Matsubara.
For the Fourier component index $\ell=0,\ldots,N-1$, the kinetic
frequencies $\Omega_{\ell,\alpha}$ are
\begin{align}
    \Omega_{\ell,\mathrm T}
    &=\frac{2N}{\beta\hbar}
      \sin\!\left(\frac{\pi\ell}{N}\right), \label{eq:trotter-frequency}\\
    \Omega_{\ell,\mathrm M}
    &=\frac{2\pi}{\beta\hbar}\min(\ell,N-\ell). \label{eq:kinetic-frequencies}
\end{align}
For either $\alpha=\mathrm T$ or $\mathrm M$, the corresponding
kinetic kernel and ring-polymer potential are
\begin{align}
    \mathbf{K}_\alpha
    &=\mathbf{C}\operatorname{diag}
      (\Omega_{\ell,\alpha}^2)\mathbf{C}^{\mathrm T}, \label{eq:kinetic-matrix}\\
    U_\alpha(\boldsymbol{x})
    &=\frac{m}{2}\sum_{j,j'=1}^{N}
      (\mathbf{K}_\alpha)_{jj'}\,
      \boldsymbol{x}_j\cdot\boldsymbol{x}_{j'}
      +\sum_{j=1}^{N}V(\boldsymbol{x}_j), \label{eq:bead-action}
\end{align}
where the Trotter choice recovers Eq.~\eqref{eq:trotter-action}.
At fixed temperature, Matsubara frequencies shared by different
bead numbers remain unchanged.
Both methods evaluate the original PES at each bead and use the same quadrature rule to compute the potential contribution to the action.
The two paths through the same beads appear nearly identical in
Fig.~\ref{fig:representation}(a), but their imaginary-time velocities
differ markedly [Fig.~\ref{fig:representation}(b)]. The Trotter
kinetic term corresponds to linear interpolation between successive
beads, so the velocity is constant within each interval and can
jump at the beads. Matsubara Fourier interpolation captures the
smooth variation of the velocity along the instanton path. At the
turning point, for example, the Matsubara velocity passes through
zero continuously, whereas the Trotter velocity changes sign abruptly.

\begin{figure*}[t]
  \centering
  \includegraphics[width=\linewidth]{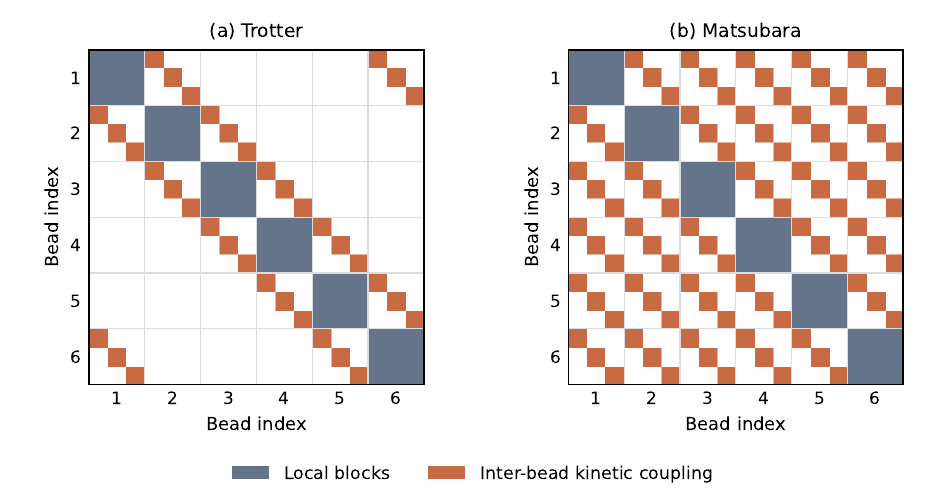}
  \caption{Schematic bead-block sparsity of the mass-weighted
  ring-polymer Hessian before zero-mode projection.
  The illustration uses 6 beads with 3 degrees of freedom per bead.
  Gray diagonal blocks
  contain the local PES Hessians and diagonal kinetic contributions.
  Orange entries show kinetic coupling between beads, with each
  off-diagonal block proportional to the coordinate-space identity.
  (a) Trotter coupling is restricted to neighboring beads, including
  the periodic first-to-last connection, whereas (b) Matsubara
  coupling extends to all bead pairs.}
  \label{fig:hessian-sparsity}
\end{figure*}

For each representation, we optimize the corresponding ring-polymer
potential to find the instanton.
At the resulting path $\widetilde{\boldsymbol{x}}$, the $Nf\times Nf$
mass-weighted ring-polymer Hessian has bead blocks
\begin{equation}
  \frac{1}{m}(\nabla^2U_\alpha)_{jj'}
  =(\mathbf{K}_\alpha)_{jj'}\mathbf{I}_f
  +\delta_{jj'}\frac{\nabla^2V(\widetilde{\boldsymbol{x}}_j)}{m},
  \label{eq:matsubara-hessian}
\end{equation}
where $\mathbf{I}_f$ is the $f\times f$ identity matrix,
$\delta_{jj'}$ is the Kronecker delta, and
$\nabla^2V(\widetilde{\boldsymbol{x}}_j)$ is the PES Hessian at bead $j$.
Figure~\ref{fig:hessian-sparsity} shows nearest-neighbor bead coupling
for the Trotter Hessian and coupling between all bead pairs for the
Matsubara Hessian, with off-diagonal blocks proportional to
$\mathbf{I}_f$ in both cases.

\subsection{Fluctuation prefactor and tunneling rate}
\label{subsec:local-tail}

We retain the $N$ lowest Matsubara frequencies for both the instanton
and the reactant, counting degenerate frequencies separately.
The resulting finite-spectrum rate $k_{\mathrm M}^{\mathrm{fin}}$ has the same form
as the Trotter rate in Eq.~\eqref{eq:trotter-rate}. We replace
$U_{\mathrm T}$ with $U_{\mathrm M}$ and the vibrational factors
$Z_{\mathrm T}^{\mathrm{vib}}$ and $Z_{\mathrm R,\mathrm T}^{\mathrm{vib}}$
with their Matsubara counterparts,
\begin{align}
    Z_{\mathrm M}^{\mathrm{vib},\mathrm{fin}}
    &=c_{\mathrm M}^{f}N^{f_0+1}
      \sqrt{\frac{2\pi mB_{N,\mathrm M}}{\beta_N\hbar^2}}\,
      \prod_{k=f_0+2}^{Nf}
      \frac{1}{\beta_N\hbar|\eta_{k,\mathrm M}|}, \label{eq:finite-instanton-factor}\\
    Z_{\mathrm R,\mathrm M}^{\mathrm{vib},\mathrm{fin}}
    &=c_{\mathrm M}^{f}\prod_{a=1}^{f}\sideset{}{'}\prod_{\ell=0}^{N-1}
      \frac{1}{\beta_N\hbar\sqrt{\Omega_{\ell,\mathrm M}^2+\omega_a^2}}, \label{eq:finite-reactant-factor}
\end{align}
where $c_{\mathrm M}\equiv\prod_{\ell=1}^{N-1}(\Omega_{\ell,\mathrm M}/\Omega_{\ell,\mathrm T})$
is the measure normalization per coordinate,
$B_{N,\mathrm M}$ is the Matsubara permutation factor,
$\eta_{k,\mathrm M}$ are the instanton fluctuation frequencies,
$\omega_a$ is the frequency of internal reactant mode $a$, and
the prime excludes terms with $\ell=0$ and $a\leq f_0$.
The factor $c_{\mathrm M}^{f}$ is the Jacobian of the frequency 
rescaling of the Fourier amplitudes, where the unchanged centroid
contributes unity, leaving only the $N-1$ internal modes in the product.
We obtain $B_{N,\mathrm M}$ from the tangent to an
imaginary-time shift of the trigonometric path
(Appendix~\ref{app:permutation-factor}) and $\eta_{k,\mathrm M}^2$
from the eigenvalues of the Hessian in Eq.~\eqref{eq:matsubara-hessian}
after projecting out the rigid-body and permutation directions.

The vibrational factors in $k_{\mathrm M}^{\mathrm{fin}}$ contain only the
retained low-frequency modes, while the omitted high-frequency tail
can be recovered through a local harmonic tail correction using the
bead Hessians along the optimized path.
Integrating over these omitted modes gives a correction factor
$1/\sqrt{D}$ to each vibrational partition function, where $D$ is the
corresponding tail determinant.
Each mode contributes $D(\omega_a)$ to the total tail determinant,
where $\omega_a$ is purely imaginary if PES curvature is negative.
With Matsubara frequencies $\nu_n=2\pi n/(\beta\hbar)$,
the local harmonic approximation gives
\begin{equation}
  D(\omega_a)=
  \left(1+\frac{\omega_a^2}{\nu_{N/2}^2}\right)
  \prod_{n=N/2+1}^{\infty}
  \left(1+\frac{\omega_a^2}{\nu_n^2}\right)^2.
  \label{eq:scalar-tail}
\end{equation}
Appendix~\ref{app:tail-evaluation} derives this product from normalized
Gaussian integrals and gives its stable evaluation.

To obtain the approximate tail determinant for the instanton path, we multiply the local
harmonic factors $D(\omega_{j,a})$ over modes $a$ at bead $j$, then take
the geometric mean over all beads to give
\begin{equation}
  \bar{D}
  =\left[\prod_{j=1}^{N}\left(\prod_{a=1}^{f}
        D(\omega_{j,a})\right)\right]^{1/N}.
  \label{eq:local-tail}
\end{equation}
For the harmonic reactant, the frequencies are the same at every bead,
so the geometric mean reduces to $D_{\mathrm R}\equiv\prod_a D(\omega_a)$.
The corrected reactant vibrational partition function,
$Z_{\mathrm R}^{\mathrm{vib}}\equiv Z_{\mathrm R,\mathrm M}^{\mathrm{vib},\mathrm{fin}}/\sqrt{D_{\mathrm R}}$,
equals the exact quantum harmonic result
(Appendix~\ref{app:tail-evaluation}).
Earlier Fourier path-integral studies treated these omitted modes
by partial averaging, in which the potential is averaged over
high-frequency displacements.\cite{Doll1985,Coalson1986}
In harmonic-reference partial averaging, the high-frequency contribution
of a reference harmonic potential is evaluated analytically, and the
residual potential is averaged over the same modes.\cite{LobaughVoth1992,Hwang1999}
For a constant Hessian, our tail determinant reproduces the same harmonic
product if the reference has the same curvature and both calculations
include the same omitted modes.
In real-time Matsubara dynamics, Prada, P{\'o}s, and Althorpe
used a harmonic approximation for the high-frequency tail of an
oscillator coupled to a dissipative bath.\cite{Prada2023}
Here the omitted modes contribute to the fluctuation determinants
of the instanton and the reactant.

For the Gaussian integrals to converge, every omitted mode must have
positive total curvature, $\nu_n^2+\omega_{j,a}^2>0$.
The lowest omitted frequency, $\nu_{N/2}=\pi N/(\beta\hbar)$, must
therefore be greater than $\omega_{\mathrm{im}}$, the largest magnitude of any
local imaginary frequency along the instanton path. The bead number
must satisfy $N>\beta\hbar\omega_{\mathrm{im}}/\pi$.

Combining the instanton and reactant tail factors gives the Matsubara RPI rate
\begin{equation}
    k_{\mathrm M}=k_{\mathrm M}^{\mathrm{fin}}
\sqrt{D_{\mathrm R}/\bar{D}}
    =\frac{1}{2\pi\beta\hbar}\frac{Z^{\mathrm{trans}}Z^{\mathrm{rot}}
             Z_{\mathrm M}^{\mathrm{vib}}}
            {Z_{\mathrm R}^{\mathrm{trans}}
Z_{\mathrm R}^{\mathrm{rot}}Z_{\mathrm R}^{\mathrm{vib}}}
      e^{-\beta_N U_{\mathrm M}},
  \label{eq:mi-rate}
\end{equation}
where $Z_{\mathrm M}^{\mathrm{vib}}\equiv Z_{\mathrm M}^{\mathrm{vib},\mathrm{fin}}/\sqrt{\bar{D}}$.
For models without external degrees of freedom the corresponding
factors are unity.

\section{Numerical implementation}
\label{sec:numerical-implementation}

\subsection{Instanton path optimization}
\label{subsec:path-optimization}

Since the instanton trajectory folds back on itself,
$\boldsymbol{x}_{N+1-j}=\boldsymbol{x}_j$ for $j=1,\ldots,N/2$.
In the Trotter discretization, a single spring at each end connects
the half-ring to its mirror image. Both springs have zero length
on this symmetric path, so their contributions to $U_{\mathrm T}$
vanish. The remaining terms occur in identical pairs,
so the instanton can be located by optimizing a
half-ring potential, $U_{\mathrm T}/2$.\cite{Richardson2018Review}
In the Matsubara representation, each bead couples to every bead
in the other half of the ring (Fig.~\ref{fig:hessian-sparsity}).
Restricting both indices in the kinetic term of
Eq.~\eqref{eq:bead-action} to the first $N/2$ beads would omit
these couplings. In both methods, we evaluate $U_\alpha$ and its
gradient on the full ring while varying only the $N/2$ independent
bead positions.

We use sequential cooling,\cite{Rommel2011Optimization} starting
just below the crossover temperature with a small number of beads.
As we gradually increase $N$, each optimized path serves as the
initial guess at the next lower temperature.
For both methods,
we initialize the beads by displacing the transition-state geometry
along the unstable mode, with the displacement varying as a cosine
of the bead index.\cite{Richardson2018Review}
To increase $N$, the standard Trotter procedure uses spline
interpolation.\cite{Richardson2018Review} 
For the Matsubara method,
we construct a continuous path by Fourier interpolation of the
converged bead coordinates and sample it at equally spaced points
on the finer imaginary-time grid.
We can optimize the path using the Newton--Raphson algorithm
or a mode-following algorithm.\cite{Rommel2011Optimization,Richardson2018Review}

\subsection{Prefactor evaluation}
\label{subsec:prefactor-evaluation}

To evaluate the prefactor, we project the rigid-body and permutation
modes out of the full ring-polymer Hessian $\mathbf{H}=\nabla^2 U_{\alpha}/m$ in
Eq.~\eqref{eq:matsubara-hessian}.
We obtain the rigid-body modes from uniform translations of all beads
and infinitesimal rotations about the ring polymer's center of mass.
For the permutation mode, we use the forward differences
$\widetilde{\boldsymbol{x}}_{j+1}-\widetilde{\boldsymbol{x}}_j$
in the Trotter method and the Fourier derivative of the path in the
Matsubara method (Appendix~\ref{app:permutation-factor}).
We use the orthogonal projector
$\mathbf{P}=\mathbf{I}-\mathbf{Q}\mathbf{Q}^{\mathrm T}$,
where $\mathbf{I}$ is the identity matrix
and the $f_0+1$ columns of $\mathbf{Q}$ form an orthonormal basis
for the excluded modes. We diagonalize
$\mathbf{P}\mathbf{H}\mathbf{P}$ on the retained
subspace and require exactly one negative eigenvalue before evaluating
Eq.~\eqref{eq:finite-instanton-factor}.

We compute the tail correction $\bar{D}$ as a postprocessing step
that reuses the bead Hessians already available from the prefactor calculation and
requires no additional PES evaluations. For each local mode, we
evaluate $D(\omega)$ using the Gamma function expression in
Eq.~\eqref{eq:tail-gamma} without imposing an upper frequency cutoff.
For small curvatures, we instead evaluate $\ln D(\omega)$ using
the series in Eq.~\eqref{eq:tail-zeta} to avoid numerical cancellation.
We can also evaluate the Matsubara rate directly from the coordinates,
energies, and Hessians of an optimized Trotter path. This fixed-path
estimate is approximate because the path is generally not stationary
with respect to $U_{\mathrm M}$.

\subsection{Adaptive imaginary-time grids}
\label{subsec:eckart-mapping}

At low temperatures, the instanton spends much of its imaginary
time near the turning points. Uniform time steps then place many
beads where the geometry changes little and few where it changes
rapidly. To distribute the beads more evenly in configuration
space, Rommel and K\"astner\cite{RommelKaestner2011Grids} introduced
an adaptive imaginary-time grid based on potential energies along
a previously optimized instanton path. In calculations of tunneling
splittings, Cvita\v{s} and Althorpe explored variable time steps for
locating instantons and interpolated the optimized paths onto a finer
grid to evaluate the fluctuation prefactor.\cite{CvitasAlthorpe2016}
For the Matsubara method, we use a reference Eckart instanton to
set the time steps before optimizing the path on the target PES.
The Eckart-based grid employed here represents one possible choice, and
our method can readily accommodate other adaptive imaginary-time grids.
The half-ring symmetry and optimization algorithms of
Sec.~\ref{subsec:path-optimization} still apply. 
The nonuniform time steps change the weights of the kinetic and potential terms
in the action and enter the fluctuation prefactor.

We map the barrier on the target PES onto a one-dimensional Eckart
potential $V_{\mathrm E}(x)$ by matching the forward and reverse
barrier heights and the magnitude of the imaginary frequency at
the saddle point (Appendix~\ref{app:eckart-reference}).
At tunneling energy $E$, the turning points $x_-$ and $x_+$ are
the two roots of $V_{\mathrm E}(x)=E$.
We obtain the first $N/2$ bead positions $x_j$ between the turning
points by sampling half a cosine period at equally spaced values
$s_j$ of the path parameter $s$. In this parametrization, the
displacement of the reference instanton from its centroid lies
entirely in the lowest nonzero Fourier mode ($n=1$).

We determine $E$ by requiring the reference instanton to travel
from $x_-$ to $x_+$ in imaginary time $\beta\hbar/2$.
Let $\tau_j$ be the imaginary time from $x_-$ to $x_j$.
Using $d\tau/dx$ from energy
conservation and $dx/ds$ from Eq.~\eqref{eq:eckart-cosine}, we obtain
\begin{equation}
  \Delta\tau_j=\frac{\pi(x_+-x_-)\sin(2\pi s_j)}{N}
  \sqrt{\frac{m}{2[V_{\mathrm E}(x_j)-E]}}.
  \label{eq:adaptive-weights}
\end{equation}
As $T$ approaches $T_{\mathrm c}$ from below, the reference orbit
approaches harmonic motion and $\tau_j/(\beta\hbar)$ approaches $s_j$.

We construct the other half of the ring by reflection,
$x_{N+1-j}=x_j$ and $\Delta\tau_{N+1-j}=\Delta\tau_j$.
We normalize the weights to sum to $\beta\hbar$.
We align the reactant and product sides of the reference and
target paths and sample a converged uniform Matsubara path at
the mapped times to initialize the optimization.

We hold $\Delta\tau_j$ fixed and optimize the $N/2$ independent bead
coordinates on the target PES. We use the scaled Fourier
differentiation matrix $\mathbf L$ and the AM kinetic matrix
$\mathbf K_{\mathrm{AM}}$ derived in Appendix~\ref{app:adaptive-kinetic},
\begin{equation}
  L_{jj'}=\frac{\pi(-1)^{j-j'}}{N^2}
  \csc^2\!\left[\frac{\pi}{N}(j-j'-1/2)\right],
  \label{eq:midpoint-derivative}
\end{equation}
\begin{equation}
  (\mathbf{K}_{\mathrm{AM}})_{jj'}=\frac{1}{\sqrt{\Delta\tau_j\Delta\tau_{j'}}}
  \sum_{i=1}^{N}\frac{L_{ij}L_{ij'}}{\Delta\tau_{i-1/2}}.
  \label{eq:adaptive-kinetic}
\end{equation}
We define $\gamma_j=\Delta\tau_j/(\beta_N\hbar)$ as the ratio of
the time step to the uniform one. The ring-polymer
potential for AM instanton is
\begin{equation}
  \begin{aligned}
    U_{\mathrm{AM}}(\boldsymbol{x})={}&\frac{m}{2}\sum_{j,j'=1}^{N}
    \sqrt{\gamma_j\gamma_{j'}}
    (\mathbf K_{\mathrm{AM}})_{jj'}\,
    \boldsymbol{x}_j\cdot\boldsymbol{x}_{j'}\\
    &+\sum_{j=1}^{N}\gamma_j V(\boldsymbol{x}_j).
  \end{aligned}
  \label{eq:eckart-discrete}
\end{equation}

For $Z^{\mathrm{rot}}_\mathrm{AM}$, we weight each bead by $\gamma_j/N$ when
computing the ring polymer's center of mass and inertia tensor.
To construct the first $f_0$ columns of $\mathbf Q$, we scale the translational and
rotational displacements at bead $j$ by $\sqrt{\gamma_j}$ and
orthonormalize the resulting vectors. We obtain the last column
by orthogonalizing the permutation tangent against the first
$f_0$ columns and normalizing it. Appendix~\ref{app:permutation-factor}
gives the expressions for the tangent and the permutation factor
$B_{N,\mathrm{AM}}$.
We obtain the fluctuation matrix by replacing $\mathbf K_\alpha$ with
$\mathbf K_{\mathrm{AM}}$ in Eq.~\eqref{eq:matsubara-hessian}.
For the harmonic reactant, we replace $\Omega_{\ell,\mathrm M}^2$
in Eq.~\eqref{eq:finite-reactant-factor}
with the eigenvalues of $\mathbf K_{\mathrm{AM}}$.

Finally, we account for the local time scale in the high-frequency
tail. Treating $\gamma_j$ and the PES curvature as constant over
one short wavelength gives a local frequency $\nu_n/\gamma_j$ for
mode $n$. We therefore replace $D(\omega)$ in
Eq.~\eqref{eq:scalar-tail} by $D(\gamma_j\omega)$ and require
$\nu_{N/2}^2+\gamma_j^2\omega_{j,a}^2>0$ for every bead and mode.
Since the Fourier modes are defined on the uniform grid in $s$,
each bead contributes equally to the geometric mean. Even for
a harmonic reactant the scaled frequencies vary from bead to bead.
We combine both tail factors in the rate,
\begin{equation}
  k_{\mathrm{AM}}=k_{\mathrm{AM}}^{\mathrm{fin}}
  \left[\prod_{j=1}^{N}\prod_{a=1}^{f}
  \frac{D(\gamma_j\omega_a)}{D(\gamma_j\omega_{j,a})}
  \right]^{1/(2N)},
  \label{eq:adaptive-rate}
\end{equation}
where $k_{\mathrm{AM}}^{\mathrm{fin}}$ is the finite-spectrum rate evaluated with the
AM fluctuation frequencies, the permutation factor in
Eq.~\eqref{eq:adaptive-permutation}, and the Boltzmann factor
$\exp(-\beta_N U_{\mathrm{AM}})$ evaluated at the instanton.


\section{Results and Discussion}
\label{sec:results}

\subsection{Computational details}
\label{subsec:computational-details}

We assess the uniform- and adaptive-grid Matsubara methods using the two-dimensional
M\"uller--Brown model and two molecular reactions.
The M\"uller--Brown calculation follows a curved two-dimensional path
between neighboring minima.\cite{MullerBrown1979Surface}
For the molecular tests, we consider hydrogen abstraction in
\ce{H + CH4 -> H2 + CH3} on the permutationally
invariant PES of Li et al.,\cite{Li2015CH4H}
and the hydrogen-transfer step of the \emph{syn}-\ce{CH3CHOO} Criegee
intermediate toward vinyl hydroperoxide on the PES of
Kidwell et al.\cite{Kidwell2016CriegeePES}
Earlier studies used the quantum instanton approximation of Miller
et al.\cite{Miller2003QI} to calculate thermal rate constants\cite{Zhao2004CH4}
and kinetic isotope effects\cite{KarandashevVanicek2015} for hydrogen
abstraction from methane.
The three benchmarks are compared at temperatures
$T/T_{\mathrm{c}}=0.95$, 0.50, and 0.20, representing shallow, intermediate,
and deep tunneling regimes, respectively, where crossover temperature
$T_{\mathrm{c}}=\hbar\omega_{\mathrm{b}}/2\pi k_{\mathrm B}$, with
$\omega_{\mathrm{b}}$ the magnitude of the barrier imaginary frequency.
The crossover temperatures are 679~K for the M\"uller--Brown model,
341~K for \ce{H + CH4}, and 380~K for the Criegee intermediate.

The numerical rate error is
$\varepsilon(N)=[k(N)-k_{\infty}]/k_{\infty}$,
where $k(N)$ is the rate at bead number $N$, and $k_{\infty}$ is its
continuum limit.
For each system, the reference is obtained by directly extrapolating
the logarithm of the Trotter rate from four bead-number grids using
$\ln k_{\mathrm{T}}(N)=\ln k_{\infty}+c_2/N^2+c_4/N^4$.

\subsection{Rate convergence}
\label{subsec:rate-convergence}

\begin{figure}[!t]
\centering
  \makebox[\linewidth][l]{\textbf{(a)}}\par
  \includegraphics[width=\linewidth]{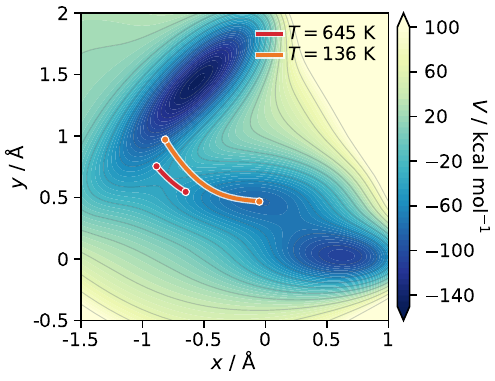}\par
  \vspace{3pt}
  \begin{minipage}[t]{0.5\linewidth}
    \noindent\makebox[\linewidth][l]{\textbf{(b)}}\par
    \includegraphics[width=\linewidth]{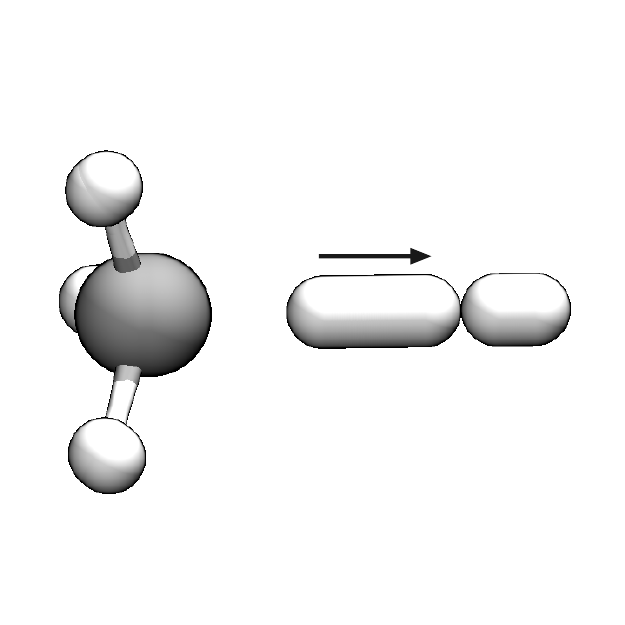}
  \end{minipage}\hfill
  \begin{minipage}[t]{0.5\linewidth}
    \noindent\makebox[\linewidth][l]{\textbf{(c)}}\par
    \includegraphics[width=\linewidth]{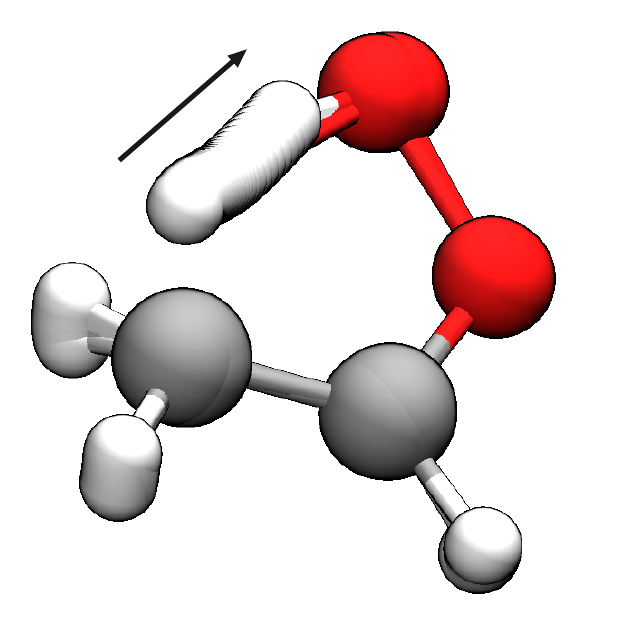}
  \end{minipage}\par
  \vspace{3pt}
  \makebox[\linewidth][l]{\textbf{(d)}}\par
  \includegraphics[width=\linewidth]{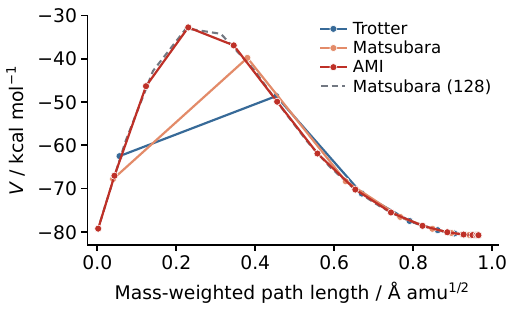}
\caption{Instanton paths and bead distributions.
(a) M\"uller--Brown paths at 645 K (red) and 136 K (orange).
Circles mark the turning points.
Superposed configurations for (b) \ce{H + CH4} and
(c) \emph{syn}-\ce{CH3CHOO}. Arrows indicate H transfer.
(d) Potential energy along the M\"uller--Brown path at 136 K.
Each solid curve connects the 16 distinct beads of a 32-bead instanton.
The horizontal coordinate is the mass-weighted arc length along the
128-bead Matsubara reference path (dashed), onto which the beads are projected.}
\label{fig:instanton-paths}
\end{figure}

Figure~\ref{fig:instanton-paths} shows the instanton paths for the
three benchmark systems.
On the M\"uller--Brown PES, the curved path extends further toward the
neighboring wells as the temperature decreases from 645 to 136 K.
The path exhibits the characteristic corner-cutting effect of
multidimensional tunneling, taking a shortcut relative to the curved
minimum-energy path.
For \ce{H + CH4} and the Criegee intermediate, the superposed bead
configurations visualize intermolecular hydrogen abstraction and
intramolecular hydrogen transfer, respectively.

\begin{figure*}[t]
  \centering
  \includegraphics[width=\linewidth]{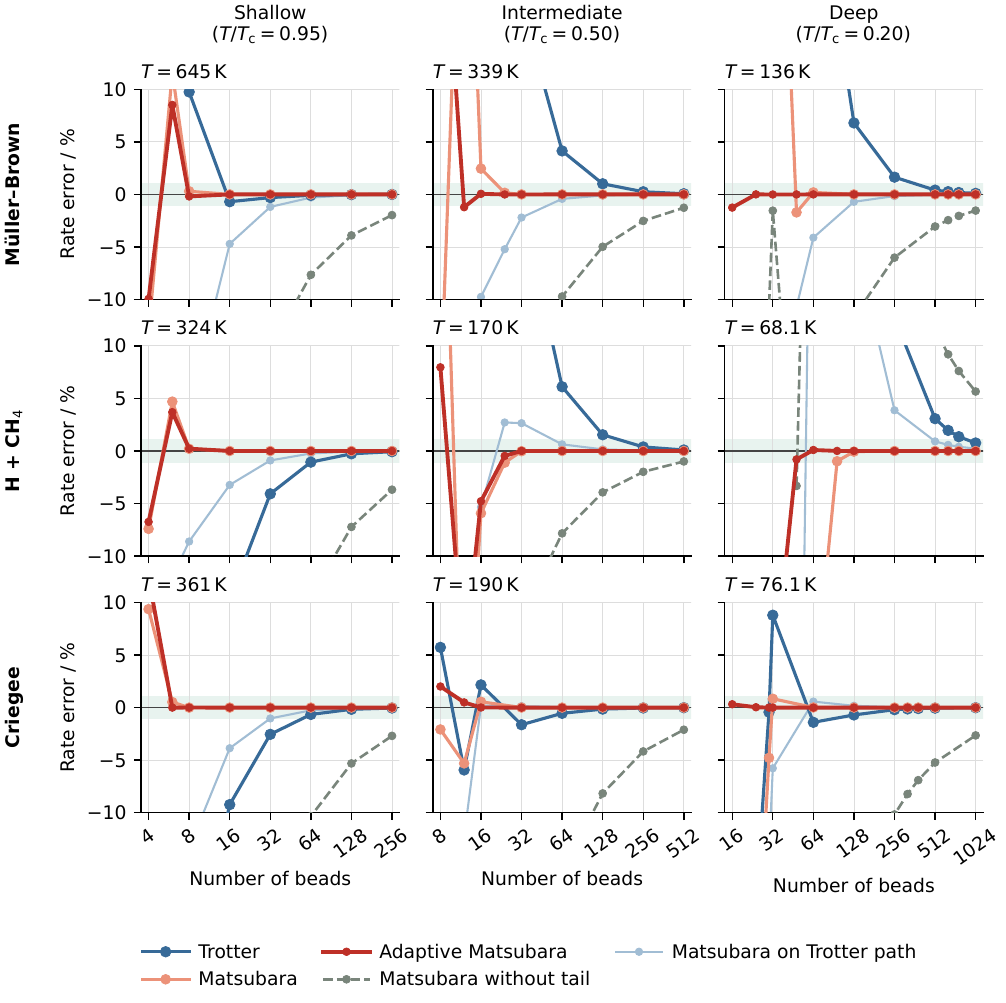}
  \caption{Relative rate errors for the M\"uller--Brown model, \ce{H + CH4}, and the Criegee intermediate at $T/T_{\mathrm c}=0.95$, 0.50, and 0.20.
  Dark blue, orange, and red curves show the Trotter, uniform-grid Matsubara, and adaptive Matsubara rates, respectively, each evaluated on its own optimized path.
  Light blue curves show uniform-grid Matsubara rates evaluated on fixed Trotter paths without reoptimization.
  Dashed gray curves show rates obtained by omitting the tail correction on the optimized uniform-grid Matsubara paths.
  Shading marks the $\pm1\%$ interval.}
  \label{fig:rate-convergence}
\end{figure*}

Figure~\ref{fig:rate-convergence} compares the convergence of Trotter, Matsubara, and AM instanton rates for
the M\"uller--Brown model, \ce{H + CH4}, and the Criegee intermediate.
Table~\ref{tab:bead-thresholds} reports the smallest bead number at which the relative rate error falls within 1\% and remains so at all larger bead numbers tested.
The uniform-grid Matsubara instanton theory reduces the bead requirement by a factor of two to sixteen across the nine conditions.
At $0.95T_{\mathrm c}$, just six beads suffice for the Criegee intermediate and eight for each of the other two systems.
At matched bead numbers, the relative rate error can be several orders of magnitude smaller with the uniform-grid Matsubara discretization compared to the Trotter discretization.
For example, the relative error falls from 57\% (Trotter) to -0.058\% (Matsubara) for \ce{H + CH4} at $T/T_{\mathrm c}=0.20$ and $N=128$.
The Matsubara instanton thus reproduces the converged semiclassical rates with remarkable accuracy using relatively few beads.

The advantages of AM instanton are particularly pronounced in the deep-tunneling regime.
At $0.20T_{\mathrm c}$, the AM instanton method achieves sustained 1\% rate accuracy with only 16--48 beads across all three systems, an 8- to 21-fold reduction relative to the Trotter method.
At $0.95T_{\mathrm c}$, as expected, the two Matsubara formulations yield almost identical performance for each system.
As illustrated in Fig.~\ref{fig:instanton-paths}d, both the Trotter and uniform-grid Matsubara methods exhibit substantial bead accumulation near the turning points, leaving very few beads to resolve the rapid motion across the barrier.
On an adaptive grid, the beads are distributed more evenly along the tunneling path in configuration space, enabling a more accurate representation of the instanton trajectory at a fixed bead number.
Relative to the uniform-grid Matsubara method, AM method reduces the minimum bead count for sustained 1\% accuracy by 25--33.3\% at $0.50T_{\mathrm c}$ and by 50--62.5\% at $0.20T_{\mathrm c}$.
The computational implications are particularly striking for \ce{H + CH4} at 68.1~K, where the bead requirement falls from 1024 with the Trotter method to 96 with the uniform-grid Matsubara method and only 48 with AM method.
Taking advantage of the half-ring symmetry of the instanton, this reduces the number of independent bead geometries at which PES Hessians are required for the prefactor calculation from 512 to just 24.

\begin{table}[htbp]
  \caption{Minimum bead numbers for sustained 1\% rate accuracy
  using the Trotter (T), uniform-grid Matsubara (M), and adaptive
  Matsubara (AM) methods.}
  \label{tab:bead-thresholds}
  \centering
  \small
  \setlength{\tabcolsep}{3pt}
  \begin{tabular}{@{}lrrrrrr@{}}
    \hline
    & & \multicolumn{3}{c}{$N_{1\%}$} & \multicolumn{2}{c}{Ratio}\\
    \cline{3-5}\cline{6-7}
    System & $T$/K & T & M & AM & T/M & T/AM\\
    \hline
    M\"uller--Brown & 645 & 16 & 8 & 8 & 2 & 2\\
                   & 339 & 256 & 24 & 16 & 10.7 & 16\\
                   & 136 & 512 & 64 & 24 & 8 & 21.3\\
    \hline
    \ce{H + CH4} & 324 & 128 & 8 & 8 & 16 & 16\\
                 & 170 & 256 & 32 & 24 & 8 & 10.7\\
                 & 68.1 & 1024 & 96 & 48 & 10.7 & 21.3\\
    \hline
    Criegee & 361 & 64 & 6 & 6 & 10.7 & 10.7\\
            & 190 & 64 & 16 & 12 & 4 & 5.3\\
            & 76.1 & 128 & 32 & 16 & 4 & 8\\
    \hline
  \end{tabular}
\end{table}

The Criegee intermediate at $0.20T_{\mathrm c}$ illustrates why we require sustained convergence. 
At $N=30$, the Trotter rate error is only $-0.43\%$, but adding just two beads raises it to $+8.8\%$.
At 30 beads, the Trotter method overestimates $\exp(-S/\hbar)$
by 93.9\% and underestimates the prefactor by 48.6\%. 
The apparent convergence at 30 beads thus results from a fortuitous
cancellation of two large errors. As Fig.~\ref{fig:action-prefactor-convergence}(c,f)
shows, even at 128 beads the Trotter errors in $\exp(-S/\hbar)$
and the prefactor are still several percent in magnitude and
opposite in sign.
Sustained 1\% rate accuracy requires 128 beads with the Trotter method, 32 with the uniform-grid Matsubara method, and 16 with AM method.
For AM method with 16 beads, the absolute relative errors in both $\exp(-S/\hbar)$ and the prefactor are already below 1\%.

The rapid convergence of the Matsubara rates depends on the
high-frequency tail correction, as the gray curves show.
On the same optimized Matsubara paths, omitting this correction
leaves appreciable rate errors even at bead numbers for which the
complete rates are already close to the reference.
The correction can act in either direction. At $0.20T_{\mathrm c}$
and $N=128$, omitting the tail overestimates the rate by 53\%
for \ce{H + CH4} and underestimates it by 19\% for the Criegee
intermediate. Both errors lie outside the plotted range.
Because the orange and gray results use identical paths and actions,
their difference comes entirely from the contribution of the omitted
high-frequency modes to the fluctuation prefactor.
An accurate path alone therefore does not ensure a converged rate.
The tail correction restores this missing Gaussian weight.

The full Matsubara rate expression, including the tail correction,
also offers a practical correction to existing Trotter rates.
We reuse the optimized Trotter path and its PES data, so the
correction requires neither reoptimization nor additional PES calls.
This fixed-path correction (light blue curves) reduces the bead number
required for sustained 1\% accuracy in seven of the nine cases.
For example, at $0.50T_{\mathrm c}$ the correction reduces the
requirement from 256 to 64 beads for both the M\"uller--Brown model
and \ce{H + CH4}.
At each $N$, the same PES data yield both the Trotter and the fixed-path
Matsubara estimates.
In applications, both estimates can be monitored as the bead number increases.

\subsection{Action and prefactor convergence}
\label{subsec:error-decomposition}

To understand why the Matsubara rates converge faster, we examine
the convergence of the action $S$ and the prefactor $A$ in
Eq.~\eqref{eq:action-prefactor} separately.
The continuum limits $S_{\infty}$ and $A_{\infty}$ are obtained in the
same way as $k_{\infty}$.
Figure~\ref{fig:action-prefactor-convergence} shows that the action and
prefactor have markedly different convergence behavior.

In the upper panels, the Matsubara action shows remarkably rapid
convergence to its continuum limit, whereas sizeable Trotter errors
remain on the same grids.
The orange and gray action curves coincide because the tail correction
acts only on the prefactor, without changing the optimized path or action.
At $N=128$, the absolute relative errors in $\exp(-S/\hbar)$ are below
$10^{-5}\%$ for the uniform-grid Matsubara method in all three cases,
compared with 0.075--3.6\% for the Trotter method.
The two methods give visually indistinguishable bead configurations
at the same $N$, yet even for identical bead coordinates the kinetic
contributions to the action differ. The Trotter finite difference
underestimates the
squared frequency of each nonzero Fourier mode by an amount of order
$N^{-2}$ at fixed mode index
[Eqs.~\eqref{eq:trotter-frequency} and~\eqref{eq:kinetic-frequencies}].
Consistent with this scaling, doubling $N$ from 64 to 128 reduces
the Trotter action error by a factor of about four in all three cases.
The Matsubara method uses the exact continuum frequency for every
retained mode and thus avoids this error. For a smooth instanton path,
the Fourier amplitudes decrease rapidly with frequency, so the
omitted modes contribute little to the action.

\onecolumngrid
\vspace*{\fill}
\noindent\begin{minipage}{\textwidth}
\expandafter\def\csname @captype\endcsname{figure}
  \centering
  \includegraphics[width=\linewidth]{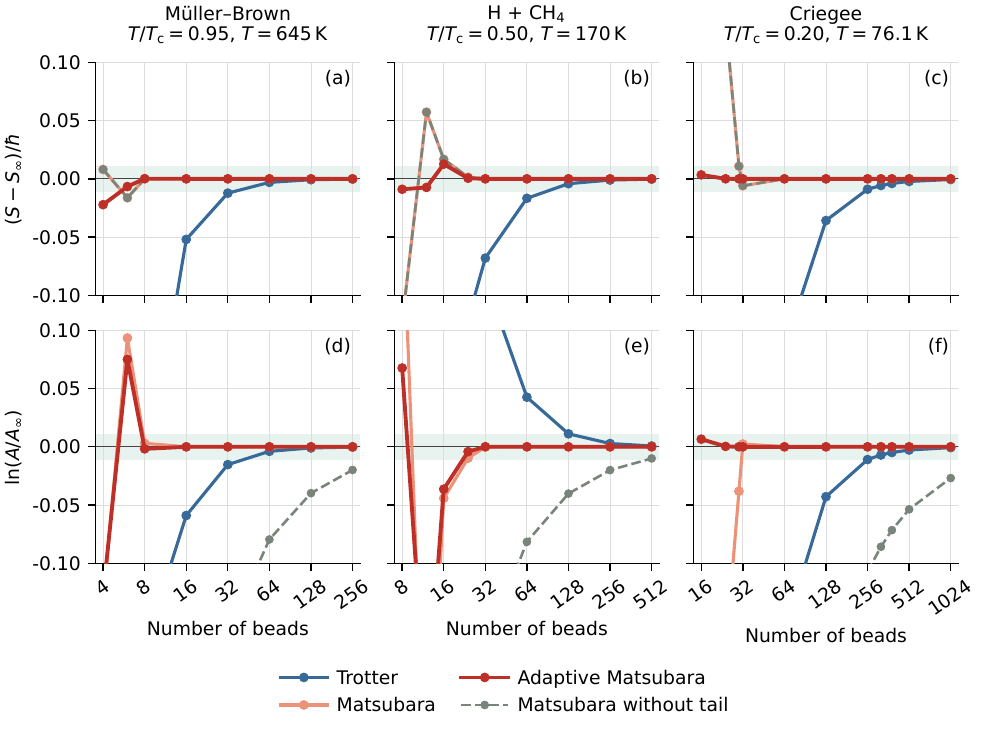}
  \caption{Convergence of the action and prefactor for the M\"uller--Brown model
  at $T/T_{\mathrm{c}}=0.95$ (left), \ce{H + CH4} at
  $T/T_{\mathrm{c}}=0.50$ (middle), and Criegee at
  $T/T_{\mathrm{c}}=0.20$ (right).
  The upper panels show $(S-S_{\infty})/\hbar$, and the lower panels
  show $\ln(A/A_{\infty})$.
  Blue, orange, and red curves show results for the Trotter method,
  the uniform-grid Matsubara method, and AM method, respectively.
  Dashed gray curves show uniform-grid Matsubara results without
  the tail correction and coincide with the orange curves in the upper panels.
  Shaded bands indicate a $\pm1\%$ relative error in $e^{-S/\hbar}$
  (top) or $A$ (bottom).}
  \label{fig:action-prefactor-convergence}
\end{minipage}\par
\clearpage
\twocolumngrid

The lower panels show how strongly the prefactor depends on the
local harmonic tail. For the M\"uller--Brown model with eight beads,
the Matsubara error in $\exp(-S/\hbar)$ is only 0.0055\%, yet the
uncorrected prefactor is 47\% too small. Including the tail reduces
the absolute prefactor error to 0.30\%.
At $N=128$, omitting the tail underestimates the prefactor by 3.9\%
for both M\"uller--Brown and \ce{H + CH4} and by 19\% for the Criegee intermediate.
Including the tail reduces the relative prefactor errors to below
$10^{-3}\%$ in all three cases, an improvement of four to six
orders of magnitude.

The advantages of adaptive sampling extend to both the action and the fluctuation prefactor, particularly in the deep-tunneling regime.
For the Criegee intermediate at $0.20T_{\mathrm c}$ and $N=24$, the uniform-grid Matsubara method underestimates both $\exp(-S/\hbar)$ and the prefactor by more than 10\% [Fig.~\ref{fig:action-prefactor-convergence}(c,f)].
At the same bead number, AM method reduces the absolute relative errors in both quantities to below 0.1\%.
The improved rate convergence thus arises from the simultaneous improvement of both contributions to the semiclassical rate.

The action and prefactor probe different aspects of the path integral.
A smooth stationary trajectory can be represented accurately by a
small number of Fourier modes, while its Gaussian fluctuation weight
accumulates contributions from all frequencies.
Although individual high-frequency fluctuations have small amplitudes,
their determinant factors collectively contribute substantially to
the instanton partition function.
The local harmonic tail recovers this weight using the existing bead
Hessians.
Combining the rapidly converged Matsubara action with the corrected
prefactor yields the improved rate convergence seen in
Fig.~\ref{fig:rate-convergence}.

Our treatment of fluctuations around the instanton remains Gaussian
even in the infinite-bead limit. Geuther et al.\ recently used Matsubara dynamics
to derive a Matsubara quantum instanton (MQI) approximation from
the short-time behavior of the flux autocorrelation function.\cite{Geuther2026MQI}
MQI includes anharmonic fluctuations and recovers the semiclassical
rate in the steepest-descent limit.

\section{Conclusions}
\label{sec:conclusions}

Bead-based Matsubara instanton theory achieves accurate semiclassical tunneling rates with reduced bead requirements.
The formulation combines rapid convergence of the Euclidean action with a local harmonic treatment of high-frequency fluctuations omitted from the explicit bead representation.
The method retains the standard ring-polymer instanton workflow and requires no electronic structure information beyond the energies, gradients, and Hessians already needed in conventional instanton calculations.
The efficiency of the Matsubara representation is further enhanced by incorporating adaptive imaginary-time grids, with increasingly pronounced benefits as the temperature decreases.
By redistributing beads along the tunneling path, the adaptive Matsubara (AM) instanton formulation improves the convergence of both the action and the fluctuation prefactor in the deep-tunneling regime.
At $0.20T_{\mathrm c}$, AM method reproduces the infinite-bead semiclassical rates to within one percent using only 16--48 beads across all three benchmark systems, an 8- to 21-fold reduction relative to the Trotter method.
Exploiting the half-ring symmetry of the instanton, this corresponds to evaluating PES Hessians at only 8--24 independent bead geometries for the fluctuation prefactor.
These features offer a route to efficient instanton calculations for larger molecular systems using high-accuracy electronic structure methods.


\section*{Acknowledgements}

This work is supported by the National Natural Science Foundation of China (Grant Nos. 22321003 and 22373021).

\appendix
\setcounter{secnumdepth}{1}
\numberwithin{equation}{section}

\section{Matsubara permutation factor}
\label{app:permutation-factor}

The optimized bead coordinates directly determine the trigonometric
path
\begin{equation}
  \begin{aligned}
    \widetilde{\boldsymbol{x}}(u)
    &=\frac{1}{N}\sum_{j=1}^{N}\widetilde{\boldsymbol{x}}_j
      \Bigg\{1+(-1)^{j-1}\cos(\pi Nu)\\
    &\quad+2\sum_{n=1}^{N/2-1}
      \cos\!\left[2\pi n\left(u-\frac{j-1}{N}\right)\right]\Bigg\},
  \end{aligned}
  \label{eq:cyclic-fourier-coefficients}
\end{equation}
where $u=\tau/(\beta\hbar)$ is dimensionless imaginary time.
The derivative of this path with respect to $u$, evaluated at bead $j$,
gives the spectral tangent
\begin{align}
    \boldsymbol{t}_j
    &=\sum_{j'=1}^{N}(\mathbf{D})_{jj'}
      \widetilde{\boldsymbol{x}}_{j'}, \label{eq:cyclic-spectral-tangent}\\
    (\mathbf{D})_{jj'}
    &=\begin{cases}
      0,&j=j',\\
      \pi(-1)^{j-j'}\cot[\pi(j-j')/N],&j\ne j'.
    \end{cases} \label{eq:spectral-derivative-matrix}
\end{align}
The permutation factor $B_N$ is defined so that $\sqrt{B_N}$ is the
Jacobian relating an imaginary-time shift, measured in bead intervals,
to arc length along the instanton orbit in path-configuration space.
Since one bead interval corresponds to $\Delta u=1/N$, the Matsubara
permutation factor is
\begin{equation}
  B_{N,\mathrm M}
  =\frac{1}{N^2}\sum_{j=1}^{N}|\boldsymbol{t}_j|^2.
  \label{eq:cyclic-explicit-factor}
\end{equation}

On an adaptive grid, the matrix $\mathbf D$ in
Eq.~\eqref{eq:spectral-derivative-matrix} differentiates the path
with respect to $s$. Converting this
derivative to a derivative with respect to $u$ introduces a factor
of $1/\gamma_j$. Scaling the displacements then gives
the AM permutation factor
\begin{equation}
  B_{N,\mathrm{AM}}=\frac{1}{N^2}\sum_{j=1}^{N}
  \frac{1}{\gamma_j}|\boldsymbol{t}_j|^2.
  \label{eq:adaptive-permutation}
\end{equation}

\section{High-frequency determinant tail}
\label{app:tail-evaluation}

Consider an $f$-dimensional harmonic system with
frequencies $\omega_a>0$.
Let $Z_N$ denote the physically normalized partition function for the
finite $N$-bead Matsubara spectrum. The infinite spectrum gives the
exact quantum harmonic partition function $Z_\infty$.
With $\nu_n=2\pi n/\beta\hbar$, the two partition functions satisfy
\begin{align}
    Z_N
    &=\prod_{a=1}^{f}\left[
      \frac{1}{\beta\hbar\omega_a}
      \prod_{n=1}^{N/2-1}
      \left(1+\frac{\omega_a^2}{\nu_n^2}\right)^{-1}
      \left(1+\frac{\omega_a^2}{\nu_{N/2}^2}\right)^{-\frac{1}{2}}
      \right], \label{eq:finite-partition}\\
    Z_\infty
    &=Z_N\prod_{a=1}^{f}
      \underbrace{\left[
      \left(1+\frac{\omega_a^2}{\nu_{N/2}^2}\right)^{-\frac{1}{2}}
      \prod_{n=N/2+1}^{\infty}
      \left(1+\frac{\omega_a^2}{\nu_n^2}\right)^{-1}
      \right]}_{D(\omega_a)^{-\frac{1}{2}}}\notag\\
    &=\prod_{a=1}^{f}\frac{1}{2\sinh(\beta\hbar\omega_a/2)}. \label{eq:tail-restored-partition}
\end{align}
The tail therefore converts the finite-spectrum partition function
$Z_N$ into the infinite-spectrum result $Z_\infty$ by restoring the
missing Nyquist partner and all higher sine--cosine pairs.
For an instanton, the local approximation replaces $\omega_a^2$ by
bead-dependent $\omega_{j,a}^2$ and combines the factors along the
path through Eq.~\eqref{eq:local-tail}, yielding
$\bar{D}$.

In the implementation, the infinite product defining $D$ is evaluated
through special functions rather than by multiplying modes up to a
frequency cutoff.
For a frequency $\omega$, define
$z=\beta\hbar\omega/2\pi$, with imaginary $z$ for
negative curvature. 
The Gamma-function product identity then gives
\begin{equation}
  \begin{aligned}
    D(\omega)
    &=\left(1+\frac{z^2}{(N/2)^2}\right)\\
    &\quad\times\left[
      \frac{\Gamma(N/2+1)^2}
      {\Gamma(N/2+1+\mathrm{i}z)\Gamma(N/2+1-\mathrm{i}z)}
    \right]^2.
  \end{aligned}
  \label{eq:tail-gamma}
\end{equation}
At small curvature, cancellation between the logarithmic Gamma terms
reduces numerical precision. In this regime, we instead evaluate the
convergent expansion
\begin{equation}
  \begin{aligned}
    \ln D(\omega)
    &=\sum_{p=1}^{\infty}
      \frac{(-1)^{p+1}(z^2)^p}{p}\\
    &\quad\times\left[(N/2)^{-2p}+2\zeta(2p,N/2+1)\right],\\
    &\quad |z^2|<(N/2)^2,
  \end{aligned}
  \label{eq:tail-zeta}
\end{equation}
where $\zeta(s,q)$ is the Hurwitz zeta function of order $s$ and offset $q$.

For comparison, the finite-$N$ Trotter
reactant vibrational partition function is
\begin{equation}
  Z_{\mathrm R,\mathrm T}^{\mathrm{vib}}
  =\prod_{a=f_0+1}^{f}
    \frac{1}{2\sinh\!\left[
      N\operatorname{arsinh}
      \left(\frac{1}{2}\beta_N\hbar\omega_a\right)\right]},
  \label{eq:trotter-reactant-vibrations}
\end{equation}
where $a$ runs over the internal vibrational modes of the reactant. In the Matsubara method, the completed
harmonic product in Eq.~\eqref{eq:tail-restored-partition} instead
gives the exact quantum harmonic reactant factor at finite $N$.

\section{Kinetic matrix on an adaptive grid}
\label{app:adaptive-kinetic}

For one Cartesian coordinate, changing the integration variable
from imaginary time $\tau$ to $s$ gives the kinetic action
\begin{equation}
  S_{\mathrm{kin}}=\frac{m}{2}\int_0^1
  \frac{(dx/ds)^2}{d\tau/ds}\,ds.
  \label{eq:adaptive-kinetic-integral}
\end{equation}
On a nonuniform grid, $d\tau/ds$ varies along the path, so we
evaluate the derivative locally. Shifting the origin of the
Fourier interpolant in Eq.~\eqref{eq:cyclic-fourier-coefficients}
by half a grid spacing places the beads at $s_j=(j-1/2)/N$.
Summing the cosine series gives
\begin{align}
  x(s)&=\sum_{j=1}^N x_j F(s-s_j), \label{eq:adaptive-interpolant}\\
  F(s)&=\frac{\sin(\pi Ns)}{N}\cot(\pi s), \label{eq:adaptive-kernel}
\end{align}
where $F$ is the periodic interpolation kernel.

The Nyquist mode $\sin(\pi Ns)$ has zero derivative at every
bead. To retain its kinetic energy, we evaluate the derivative
at the midpoints $s_{i-1/2}=(i-1)/N$. Differentiating
Eq.~\eqref{eq:adaptive-interpolant} with the kernel in
Eq.~\eqref{eq:adaptive-kernel} gives
\begin{equation}
  \frac{1}{N}\left.\frac{dx}{ds}\right|_{s_{i-1/2}}
  =\sum_{j=1}^N \underbrace{\frac{F'(s_{i-1/2}-s_j)}{N}}_{L_{ij}}x_j.
  \label{eq:adaptive-midpoint-slope}
\end{equation}

We evaluate the local weights $(d\tau/ds)/N$ at the midpoints
as in Eq.~\eqref{eq:adaptive-weights}. Midpoint quadrature of
Eq.~\eqref{eq:adaptive-kinetic-integral} then gives the discrete
kinetic action
\begin{equation}
  S_{N,\mathrm{kin}}=\frac{m}{2}\sum_{i=1}^N
  \frac{1}{\Delta\tau_{i-1/2}}
  \left(\sum_{j=1}^N L_{ij}x_j\right)^2.
  \label{eq:adaptive-kinetic-quadrature}
\end{equation}
In the scaled displacements $z_j=\sqrt{\gamma_j}\,\delta x_j$,
where $\gamma_j=\Delta\tau_j/(\beta_N\hbar)$, the kinetic matrix is
\begin{equation}
  \begin{aligned}
    (\mathbf K_{\mathrm{AM}})_{jj'}
    &=\frac{1}{m\beta_N\hbar}
      \frac{\partial^2 S_{N,\mathrm{kin}}}{\partial z_j\partial z_{j'}}\\
    &=\frac{1}{\sqrt{\Delta\tau_j\Delta\tau_{j'}}}
      \sum_{i=1}^N\frac{L_{ij}L_{ij'}}{\Delta\tau_{i-1/2}},
  \end{aligned}
  \label{eq:adaptive-kinetic-hessian}
\end{equation}
which gives Eq.~\eqref{eq:adaptive-kinetic}. Dividing the discrete
kinetic action by $\beta_N\hbar$ gives the kinetic term in
Eq.~\eqref{eq:eckart-discrete}, since
$\sqrt{\Delta\tau_j\Delta\tau_{j'}}/(\beta_N\hbar)=\sqrt{\gamma_j\gamma_{j'}}$.

On a uniform grid, both sets of weights equal $\beta_N\hbar$.
For $1\le n<N/2$, $\mathbf L$ maps each sine--cosine pair to
an orthogonal pair on the midpoint grid with amplitudes scaled
by $2\pi n/N$. It annihilates the centroid and maps the Nyquist
mode $(-1)^{j-1}$ to $\pi(-1)^{i-1}$. Thus
$\mathbf L^{\mathrm T}\mathbf L$ has
eigenvalues $(\beta_N\hbar\Omega_{\ell,\mathrm M})^2$ in the Fourier
basis of Eq.~\eqref{eq:kinetic-matrix}, and
\begin{equation}
  \mathbf K_{\mathrm{AM}}
  =\frac{\mathbf L^{\mathrm T}\mathbf L}{(\beta_N\hbar)^2}
  =\mathbf K_{\mathrm M}.
  \label{eq:adaptive-uniform-limit}
\end{equation}
The two kinetic actions therefore agree for any even $N$ on a uniform grid.

\section{Reference Eckart potential}
\label{app:eckart-reference}

Let $V_{\mathrm R}^{\ddagger}$ and $V_{\mathrm P}^{\ddagger}$ denote
the forward and reverse barrier heights, respectively, and let
$\omega_{\mathrm b}$ denote the magnitude of the imaginary frequency
at the saddle point. The Eckart potential is given by\cite{Richardson2018Review}
\begin{equation}
  V_{\mathrm E}(x)=\frac{\Delta V}{1+e^{-2x/\sigma}}
  +\frac{V_{\mathrm s}}{\cosh^2(x/\sigma)},
  \label{eq:eckart-reference}
\end{equation}
where $x$ is the reference coordinate, $\Delta V$ is the reaction
energy, $V_{\mathrm s}$ is the amplitude of the symmetric barrier
component, and $\sigma$ determines the barrier width.
These parameters are given by
\begin{align}
  \Delta V&=V_{\mathrm R}^{\ddagger}-V_{\mathrm P}^{\ddagger},
  \label{eq:eckart-reaction-energy}\\
  V_{\mathrm s}&=\frac14
  \left(\sqrt{V_{\mathrm R}^{\ddagger}}+
  \sqrt{V_{\mathrm P}^{\ddagger}}\right)^2,
  \label{eq:eckart-amplitude}\\
  \sigma&=\frac{1}{\omega_{\mathrm b}}
  \sqrt{\frac{2V_{\mathrm R}^{\ddagger}V_{\mathrm P}^{\ddagger}}
  {mV_{\mathrm s}}}.
  \label{eq:eckart-width}
\end{align}

For the half-ring construction of Sec.~\ref{subsec:path-optimization},
we place the reference beads between the turning points $x_-$ and
$x_+$ according to
\begin{equation}
  x_j=x_-+\frac{x_+-x_-}{2}[1-\cos(2\pi s_j)],
  \label{eq:eckart-cosine}
\end{equation}
where $s_j=(j-1/2)/N$ for $j=1,\ldots,N/2$.

\bibliography{references}

\end{document}